\documentclass[authoryear,preprint,12pt]{elsarticle}

\usepackage{amssymb}
\usepackage{amsmath}
\usepackage{bm}
\usepackage{mathtools}

\usepackage{graphicx}
\usepackage{booktabs}
\usepackage{multirow}
\usepackage{makecell}
\usepackage{array}
\usepackage{subcaption}
\DeclareCaptionFont{compact}{\renewcommand{\baselinestretch}{1.0}\footnotesize}
\usepackage{algorithm}
\usepackage{algpseudocode}

\usepackage{xcolor}
\usepackage{textcomp}
\usepackage{url}
\usepackage{hyperref}

\newcommand{\bx}{\mathbf{x}}
\newcommand{\bs}{\mathbf{s}}
\newcommand{\bu}{\mathbf{u}}
\newcommand{\bv}{\mathbf{v}}
\newcommand{\be}{\mathbf{e}}
\newcommand{\Pt}{P_t}
\DeclareMathOperator*{\argmax}{arg\,max}

\journal{Medical Image Analysis}

\begin{document}

\begin{frontmatter}

\title{FlowAtlas: Few-shot partitioning of the cardiac blood pool into chambers and vessels from blood-flow signatures and anatomy in 4D flow MRI}

\author[lilly]{Atharva Hans\corref{cor}}
\ead{atharva.hans@lilly.com}
\author[purdue]{Abhishek Singh}
\author[cnh]{Yue-Hin Loke}
\author[lilly,purdue]{Pavlos P.~Vlachos\corref{cor}}
\ead{pavlos.vlachos@lilly.com}
\cortext[cor]{Corresponding authors.}

\affiliation[lilly]{
  organization={Eli Lilly and Company},
  city={Indianapolis},
  state={IN},
  postcode={46285},
  country={USA}
}

\affiliation[purdue]{
  organization={School of Mechanical Engineering, Purdue University},
  city={West Lafayette},
  state={IN},
  postcode={47907},
  country={USA}
}

\affiliation[cnh]{
  organization={Department of Radiology, Children's National Hospital},
  city={Washington},
  state={DC},
  country={USA}
}

\begin{abstract}
Quantities derived from four-dimensional (4D) flow magnetic resonance imaging (MRI) are defined per chamber or vessel, but automatic segmentation often delivers one unlabeled blood pool. Neural networks that label its compartments need tens to hundreds of annotated hearts, rare in congenital heart disease. We present FlowAtlas, which partitions a given time-resolved blood-pool mask into compartments using three to seven annotated hearts. Its premise is that flow carries evidence of compartments that complements blood-pool anatomy. A classifier maps the flow signature of each voxel, whether it holds blood and how that blood moves over the cardiac cycle, to compartment probabilities, without seeing where the voxel lies. Three-dimensional networks fuse this flow evidence with the anatomy. Each annotated heart receives evidence from a classifier trained without that heart, so the networks learn how far to trust it. On four normal and eight Fontan hearts with expert masks and clinical velocities, FlowAtlas reaches a leave-one-heart-out mean Dice of 0.989 (normal) and 0.961 (Fontan), against 0.987 and 0.939 without flow evidence. With the same inputs, nnU-Net reaches 0.986 and 0.936 and multi-atlas label fusion 0.975 and 0.861. With four annotated Fontan hearts, FlowAtlas outperforms nnU-Net trained on all seven. Its volume and kinetic energy curves are the closest of the three methods to expert-derived curves (mean differences 1.5--5.8\%). With automatically reconstructed inputs, flow evidence raises Dice in 11 of 12 hearts, to 0.959 and 0.961 where masks and annotation overlap. FlowAtlas yields compartment-resolved volumes and kinetic energies from few annotated hearts, including single-ventricle hearts.
\end{abstract}

\begin{graphicalabstract}
\centering
\includegraphics[width=\textwidth]{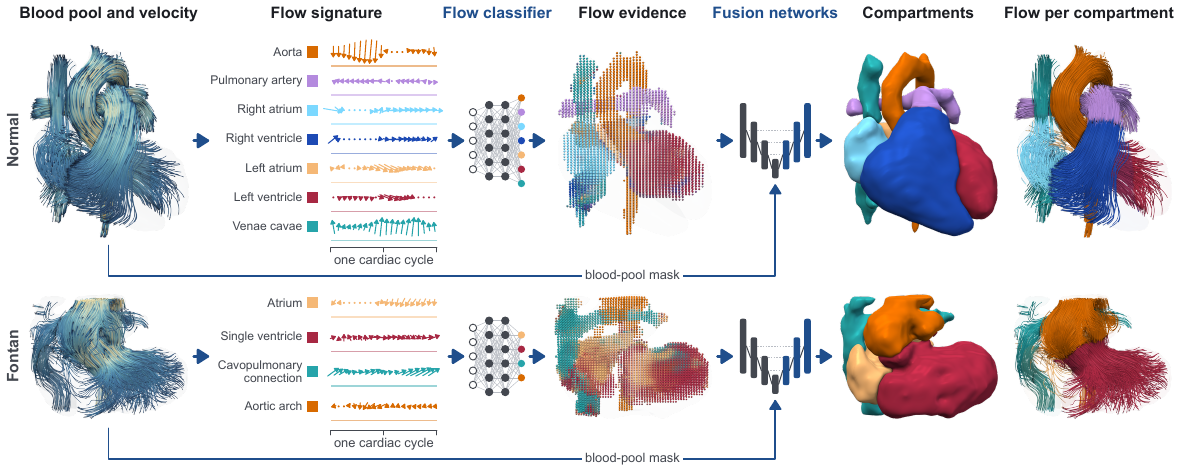}
\end{graphicalabstract}

\begin{highlights}
\item FlowAtlas labels chambers and vessels in a blood-pool mask from 3--7 annotated hearts.
\item A classifier turns the velocity history of a voxel into evidence for its compartment.
\item 3D networks fuse flow evidence with anatomy and learn how far to trust it.
\item FlowAtlas gives volume and kinetic energy curves closest to expert-derived ones.
\item Flow evidence helps most in Fontan hearts hardest to partition from anatomy alone.
\end{highlights}


\end{frontmatter}

\section{Introduction}

Four-dimensional (4D) flow magnetic resonance imaging (MRI) measures the velocity of blood throughout the heart and great vessels over the cardiac cycle~\citep{markl20124d,dyverfeldt2015consensus,bissell20234d}. Most quantities derived from it are defined per anatomical compartment, a chamber or a vessel. Examples are ventricular volumes and ejection fraction~\citep{hsiao2012rapid}, valve flows~\citep{westenberg2008mitral}, the kinetic energy of each ventricle~\citep{carlsson2012quantification,kanski2015left} and the transit of blood through the left ventricle~\citep{bolger2007transit,eriksson2010semiautomatic}. Because the compartments change shape over the cycle, these quantities require two segmentations at every cardiac phase: the blood pool, and its partition into compartments. Both are often drawn or corrected by hand, which limits the routine use of 4D flow MRI~\citep{zhuang2021role,bissell20234d}.

The first segmentation can be automated. In vessels, blood-pool masks are obtained from phase-contrast angiograms~\citep{dyverfeldt2015consensus,bissell20234d}, from statistical tests on the velocity~\citep{rothenberger2023_4DflowSDM} and from networks trained on annotated vessels~\citep{berhane2020_4Dseg,marin20234d}. In the heart, SMURF (Scalable Method for Unsupervised Reconstruction of Flow) needs no labels: it infers the blood-pool geometry jointly with the velocity field of each patient~\citep{hans2026smurf}. These methods delineate the blood pool as one region. They do not say which of its voxels belong to which chamber or vessel.

The second segmentation has been automated only where many annotated studies exist. Supervised networks segment the chambers and great vessels~\citep{bustamante2023deep,recent_gall2026wholeheart}, single chambers~\citep{recent_sun2024lv,recent_leite2026la}, the great arteries~\citep{fujiwara2022segmentation} or vessel cross-sections~\citep{recent_yeluru2026shunt} from 4D flow MRI. They read its magnitude images~\citep{recent_gall2026wholeheart}, in some cases together with the velocity~\citep{recent_sun2024lv}. Others segment the ventricles on cine images registered to the 4D flow data~\citep{corrado2022biventricular}. Each was trained on tens to hundreds of annotated studies and segments the anatomies that those studies contain. Congenital heart disease comprises many unique anatomies, and supervised studies have included few of them~\citep{fujiwara2022segmentation,recent_yeluru2026shunt}.

Fontan hearts are a case in point. After Fontan palliation, a single ventricle pumps blood into the aorta, and the venae cavae drain through a cavopulmonary connection to the lungs~\citep{fontan1971surgical,gewillig2005fontan}. In these hearts, the quantities derived from 4D flow MRI include the distribution of venous return to the lungs and the energy lost in this connection~\citep{bachler2013caval,jarvis2016evaluation,rijnberg2018energetics}. Annotated data for these hearts cover vessels on two-dimensional phase-contrast scans~\citep{recent_yao2026fontan} or chambers on static MRI without velocity~\citep{pace2024hvsmr}; we know of no public dataset that annotates their compartments at every phase of 4D flow MRI. A partition of Fontan hearts must therefore be learned from the few annotated hearts that one center can provide, a few-shot setting.

With a few annotated hearts, two kinds of methods apply. Atlas-based methods register each annotated heart to the new heart and fuse the transferred labels~\citep{bustamante2018multiatlas,iglesias2015multi,wang2013multi}. Their labels inherit the errors of the registration, which grow where shapes differ, as they do in congenital heart disease~\citep{zuluaga2017strengths}. Self-configuring networks such as nnU-Net adapt their architecture and training to each dataset and set the reference for supervised segmentation~\citep{isensee2021nnunet,isensee2024revisited}. Given the blood-pool mask and the velocity as image channels, such a network must learn from the same few hearts what each compartment looks like and what its flow looks like.

Our premise is that the flow carries evidence of the compartments that complements the anatomy of the blood pool, and that a few annotated hearts supply many examples of it. Each compartment moves blood in its own way over the cardiac cycle. The ventricles fill in diastole and eject in systole, when the atria fill~\citep{hoit2014left}. The great arteries carry a systolic jet, and the venae cavae and the cavopulmonary connection carry flow throughout the cycle. Direction follows the anatomy as well: blood runs toward the feet in the descending aorta and toward the head in the inferior vena cava. This is why voxels on either side of a valve or a vascular junction have different velocity histories, even where the blood pool shows no boundary. In 4D flow MRI, one annotated heart supplies 27,000 to 61,500 such velocity histories, one per blood-pool voxel, but only one example of anatomy. Where the anatomy of a new heart differs from that of the annotated hearts, its flow can still indicate the compartments.

\begin{figure*}[!htbp]
  \centering
  \includegraphics[width=\textwidth]{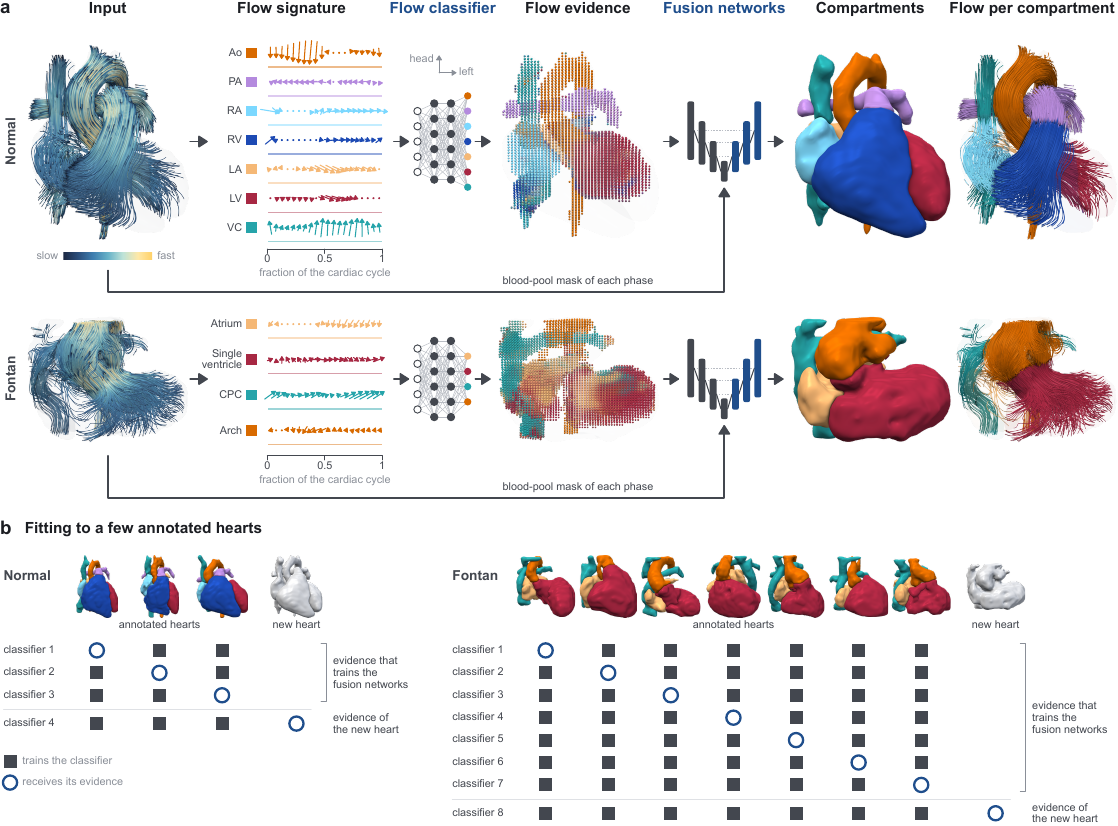}
\caption{FlowAtlas. (a) Partition of a normal and a Fontan heart. The input is the blood-pool mask and the velocity at every phase; for display, the velocity is drawn as streamlines at the phase of largest speed, colored by speed. Flow signature: the normalized velocity (Eq.~\eqref{eq:velocity}) of one representative voxel per compartment at 20 fractions of the cardiac cycle, drawn as arrows in the coronal plane (dots: small in-plane velocity), with a line where the voxel holds blood. The Ao voxel lies in the descending aorta and the VC voxel in the inferior vena cava. The flow classifier maps every signature to flow evidence, shown as voxels whose color mixes the compartment colors by the classifier's probabilities. The fusion networks read this evidence with the mask of each phase and return the compartments, shown at end-diastole. Flow per compartment: the input streamlines colored by the compartment they pass through. (b) Fitting to the annotated hearts, with the hearts of (a) as new hearts. Each annotated heart receives its evidence from a classifier trained on the other annotated hearts (classifiers 1--3 or 1--7), and this evidence trains the fusion networks. The new heart receives its evidence from the classifier trained on all annotated hearts (classifier 4 or 8). Ao: aorta; PA: pulmonary artery; RA, LA: right and left atrium; RV, LV: right and left ventricle; VC: venae cavae; CPC: cavopulmonary connection; Arch: aortic arch.}
  \label{fig:overview}
\end{figure*}

We present FlowAtlas, which builds on this premise to partition a given time-resolved blood-pool mask (Fig.~\ref{fig:overview}). Each voxel carries a flow signature, which records over the cardiac cycle whether the voxel holds blood and its velocity vector. A classifier trained on the voxels of the annotated hearts maps the signature to flow evidence, the probability of each compartment given the flow of the voxel alone. Three-dimensional fusion networks then partition each phase from the mask and the flow evidence. The classifier reads one voxel at a time, without its position, and the networks read no velocity, so the annotated hearts teach flow and anatomy separately. Training uses cross-fitted evidence: the evidence of each annotated heart comes from a classifier trained without that heart, so the networks learn how far the evidence of a new heart can be trusted. As in atlas-based methods, a few annotated hearts carry the knowledge of the compartments; FlowAtlas transfers it through flow and anatomy, without registration.

FlowAtlas is evaluated by leave-one-heart-out cross-validation on four normal and eight Fontan hearts. We compare it with nnU-Net and with multi-atlas registration and joint label fusion in Advanced Normalization Tools (ANTs)~\citep{avants2008symmetric,wang2013multi}, referred to as ANTs multi-atlas. Both run with their published code on the same masks and velocities. A variant of FlowAtlas whose networks read the mask alone, without flow evidence, measures what the flow adds. Our contributions are as follows:
\begin{itemize}
\item A flow signature and a flow classifier that turn the velocity history of a voxel, without its position, into evidence for its anatomical compartment. The classifier is trained on single voxels, so each annotated heart supplies tens of thousands of examples.
\item Fusion of this evidence with the anatomy of the blood pool by networks trained on cross-fitted evidence, which teaches them how far to trust the evidence of a new heart.
\item An evaluation against nnU-Net, multi-atlas label fusion and a variant without flow evidence, in normal and Fontan hearts, with expert masks and with masks reconstructed without labels. FlowAtlas reaches the highest mean Dice of the three methods, and with four annotated Fontan hearts it outperforms nnU-Net with all seven. On average, the volumes and kinetic energies of its compartments are the closest to expert-derived values.
\end{itemize}

\section{Related work}\label{sec:related}

FlowAtlas names the parts of a given segmentation. This task has been studied for trees: methods label the branches of airways~\citep{feragen2015geodesic}, of cerebral arteries~\citep{bogunovic2013willis} and of coronary arteries~\citep{wu2019coronary} from the geometry and topology of the tree. One method segments and labels the cerebral arteries in one step~\citep{robben2016simultaneous}. These methods rely on the branching structure of a tree, which the chambers of the heart do not have, and none of them uses flow. FlowAtlas draws on three lines of work: segmentation from few annotated subjects, the labeling of voxels by their flow, and the training of one model on the output of another.

\paragraph{Segmentation from few annotated subjects} Multi-atlas segmentation transfers the labels of annotated subjects to a target by registration and fuses them, by majority voting~\citep{rohlfing2004evaluation,heckemann2006automatic} or by weighting each atlas by its local similarity to the target~\citep{iglesias2015multi}, as in joint label fusion, which also accounts for errors that atlases share~\citep{wang2013multi}. It has been applied to 4D flow MRI with images derived from the flow~\citep{bustamante2018multiatlas}, after a single-atlas method for the great vessels~\citep{bustamante2015atlas}. Few-shot networks segment a structure from a few annotated images after training on annotated images of other structures~\citep{roy2020squeeze} or on unlabeled images~\citep{ouyang2020self}. One-shot methods synthesize training examples from one atlas by transformations learned from unlabeled images~\citep{zhao2019data}. Promptable foundation models segment structures in intensity images from prompts given for each image~\citep{ma2024segment}; they do not read the velocity. All of these methods learn from images where a structure lies and what it looks like. Where they use the flow, it enters as an image to be registered or as channels of a network.

\paragraph{Flow as a feature of single voxels} In phase-contrast angiograms, vessels have been segmented from the speed and the local coherence of the flow direction~\citep{chung2002fusing}. The time course of the velocity has itself been used to label voxels. It delineates lumens with pulsatile flow in phase-contrast MRI~\citep{alperin2003pubs} and vessels in 4D flow MRI~\citep{rothenberger2023_4DflowSDM}, and the temporal correlation of velocity patterns tells pulmonary arteries from veins~\citep{vanamerom2009classification}. These methods separate two classes within one subject. A signature of the vector field of a whole chamber has been used to quantify its flow~\citep{nallamothu2024signature}; the flow signature of this work describes one voxel. FlowAtlas classifies the velocity history of each voxel into the compartments of the blood pool with a classifier trained across hearts, so its training examples are voxels, not subjects.

\paragraph{Stacked classifiers and cross-fitting} Feeding the output of one classifier to a second is the principle of stacked generalization~\citep{wolpert1992stacked} and of auto-context, in which a classifier reads the probability maps of its predecessor~\citep{tu2010autocontext}. If the first classifier is applied to its own training data, the second sees inputs that are correct more often than they will be at test time. For this reason, stacking and cross-fitting compute the input for each training example with a model that was not trained on that example~\citep{wolpert1992stacked,chernozhukov2018double}. In medical image segmentation, corrective learning trains a second classifier on the output of a first method~\citep{wang2011corrective}. In the cascade of nnU-Net, the second network is trained on predictions that the first made, in cross-validation, for images it was not trained on~\citep{isensee2021nnunet}. FlowAtlas applies this principle across hearts: its first stage classifies the flow of single voxels, its second stage is a network over the blood pool, and the evidence of each annotated heart comes from a classifier trained on the other hearts.

\section{Method}\label{sec:method}

\subsection{Problem statement and overview}\label{sec:problem}
At each cardiac phase $t = 1,\dots,N_t$, the input is a binary blood-pool mask $\Pt$, the set of voxels that contain blood, and the velocity $\bu_t(\bx)$ at the center $\bx$ of every voxel. Voxels are indexed by $i$ and centered at $\bx_i$. Each heart belongs to a category, here normal or Fontan, which sets the compartments $k = 1,\dots,K$. A normal heart has $K = 7$: aorta, pulmonary artery, right atrium, right ventricle, left atrium, left ventricle and venae cavae. A Fontan heart has $K = 4$: atrium, single ventricle, cavopulmonary connection and aortic arch. FlowAtlas learns from $A$ annotated hearts of the same category, each with a mask, a velocity and expert compartment labels at every phase. The task is to assign each voxel $i \in \Pt$ at each phase $t$ a compartment $z_{it} \in \{1,\dots,K\}$. FlowAtlas takes the mask as given; the experiments use expert masks and masks reconstructed by SMURF (Section~\ref{sec:data}). Supplementary Table~1 lists the symbols.

A few annotated hearts supply many voxels but few examples of anatomy, so FlowAtlas learns the flow from voxels and the anatomy from hearts, with two models (Fig.~\ref{fig:overview}a). A classifier maps the flow signature of one voxel to flow evidence, without the position of the voxel (Sections~\ref{sec:signature} and~\ref{sec:evidence}). Fusion networks combine this evidence with the anatomy of the blood pool at each phase (Section~\ref{sec:fusion}). The networks are trained on the output of the classifier, so for each annotated heart this output comes, as for a new heart, from a classifier that was not trained on that heart (Section~\ref{sec:crossfit}). Fitting trains the classifiers and the fusion networks on the annotated hearts, and partitioning applies them to a new heart (Section~\ref{sec:settings}). The two stages are trained one after the other, not end to end, and both learn from the expert labels.

\subsection{Flow signature}\label{sec:signature}
The velocity of a single voxel is noisy, so we first average it over the neighboring blood. At phase $t$, the smoothed velocity of voxel $i \in \Pt$ is
\begin{equation}
\bar{\bu}_t(\bx_i) = \frac{\sum_{j \in \Pt} g(\bx_i - \bx_j)\,\bu_t(\bx_j)}{\sum_{j \in \Pt} g(\bx_i - \bx_j)},
\label{eq:smoothing}
\end{equation}
where $g$ is an isotropic Gaussian with a standard deviation of 4~mm, 1.5 to 2.3 voxels on the grids of this study. The average runs over blood-pool voxels only, a normalized convolution~\citep{knutsson1993normalized}, so tissue does not dilute it. Because its width is set in millimeters, it covers the same neighborhood at every voxel size.

For voxel $i$ we record two time courses. The occupancy $o_i(t)$ equals 1 if $i \in \Pt$ and 0 otherwise. It records when the voxel holds blood, and it tells a voxel without blood from a voxel whose blood is at rest; both have zero velocity in Eq.~\eqref{eq:velocity}. The normalized velocity is
\begin{equation}
\bv_i(t) = \begin{cases} \bar{\bu}_t(\bx_i)/\nu_t, & i \in \Pt,\\ \mathbf{0}, & \text{otherwise,} \end{cases}
\label{eq:velocity}
\end{equation}
where $\nu_t$ is the 90th percentile of $\lVert \bar{\bu}_t \rVert$ over $\Pt$. The normalized velocity records the direction and the speed of the blood in the voxel, relative to the rest of the heart at the same phase. Dividing by $\nu_t$ removes the differences in overall flow rate between hearts and between phases, so phases of slow and of fast flow weigh equally in the signature. A percentile, unlike the maximum, is not set by single voxels. We keep the velocity vector rather than the speed because the direction of the flow relative to the body is part of the anatomy. Its components $v^x_i$, $v^y_i$ and $v^z_i$ refer to the patient's left--right, anterior--posterior and foot--head axes. Hearts differ in heart rate and number of phases, so we sample both time courses at $B = 20$ fractions $\theta_b = (b-1)/B$ of the cardiac cycle, counted from the electrocardiographic trigger. Phase $t$ lies at fraction $(t-1)/N_t$, and values between phases follow by periodic linear interpolation. The samples form the flow signature
\begin{equation}
\bs_i = \Bigl(\bigl(o_i(\theta_b)\bigr)_{b=1}^{B},\; \bigl(v^x_i(\theta_b)\bigr)_{b=1}^{B},\; \bigl(v^y_i(\theta_b)\bigr)_{b=1}^{B},\; \bigl(v^z_i(\theta_b)\bigr)_{b=1}^{B}\Bigr) \in \mathbb{R}^{4B},
\label{eq:signature}
\end{equation}
defined for every voxel that lies in the mask at some phase (Fig.~\ref{fig:overview}a). Halving or doubling the width of the average or the number of fractions changes the mean Dice by 0.005 or less (Supplementary Results S9).

\subsection{Flow evidence}\label{sec:evidence}
A classifier $f$ maps a signature to the probability of each compartment. The classifier is a fully connected network with two hidden layers of 256 units, Gaussian error linear units~\citep{hendrycks2016gelu} and dropout~\citep{srivastava2014dropout}. As the heart beats, the interfaces between compartments move across the grid, and a voxel can change compartment over the cycle. Because a signature describes the whole cycle, the training label of a voxel is the compartment that the expert assigns to it most often over the cycle. The loss is the cross-entropy, weighted so that every compartment counts equally and the evidence does not favor large compartments.

The signature removes three differences between hearts by construction: voxel size, overall flow rate and number of phases. Three others remain: orientation, the timing of systole within the cycle, and the speed of one compartment relative to the others. To cover them, each signature is augmented by a random transformation during training. Its velocity vectors are rotated by up to $20^\circ$ about each axis, and its time courses are shifted by up to one tenth of the cycle. The velocities are scaled by a factor between 0.74 and 1.35 (Supplementary Methods S1).

The flow evidence of voxel $i$ is the output of the classifier,
\begin{equation}
\be_i = f(\bs_i) \in [0,1]^K, \qquad \sum_{k=1}^{K} e_{ik} = 1.
\label{eq:evidence}
\end{equation}
The classifier reads one signature at a time. It receives no coordinates; the mask enters only through the occupancy of the voxel, the average of Eq.~\eqref{eq:smoothing} and the scale $\nu_t$. As a result, the evidence does not depend on where a compartment lies, and it is the same at every phase. What changes over the cycle is carried by the mask of each phase, from which the fusion networks place the interfaces.

\subsection{Fusion networks}\label{sec:fusion}
Three fusion networks combine the flow evidence with the anatomy of the blood pool. Each is a three-dimensional U-Net~\citep{ronneberger2015unet,cicek2016unet3d} that partitions one phase at a time. Its input has $1+K$ channels, the mask $\Pt$ and the $K$ components of the flow evidence inside the mask, and its output is the probability $p_{ikt}$ of each compartment at every voxel. The velocity is not among its inputs. Instead, the evidence condenses the $4B = 80$ entries of a signature (Eq.~\eqref{eq:signature}) into one channel per compartment; Supplementary Results S9 compares networks that read the evidence with networks that read the signatures. Because the evidence already summarizes the cycle, the network can work on single phases, and every phase of an annotated heart is a training example of anatomy. It has four resolution levels with 32 to 256 channels and 5.6 million parameters, the size that nnU-Net configures for these data (Section~\ref{sec:baselines}; Supplementary Methods S1 and S3). The whole grid of one phase, fewer than 100 voxels along each axis, is read at once, without patches.

Training uses every phase of the annotated hearts with its expert labels. The loss is the sum of the cross-entropy and one minus the mean soft Dice~\citep{milletari2016vnet} of the compartments, a combination also used by nnU-Net~\citep{isensee2021nnunet}, over the voxels of the mask that the expert annotated. Each training example is transformed at random. Its grid is rotated by up to $20^\circ$ about each axis, scaled by a factor between 0.75 and 1.35 and deformed by a smooth random displacement. It is mirrored left to right with probability one half (Supplementary Methods S1). Mask, labels and evidence are transformed together. The mirror images stand for hearts whose compartments lie on the opposite side of the body, as in situs inversus and in some hearts with heterotaxy, an abnormal left--right arrangement of the organs found in 7\% of the patients of a binational Fontan registry~\citep{heterotaxy_fontan}. One heart of this study has such an arrangement (Section~\ref{sec:data}).

We train three networks that differ in their random seeds and average their probabilities, a deep ensemble~\citep{lakshminarayanan2017simple}, so that a partition does not rest on a single training run. Each voxel $i \in \Pt$ takes the compartment
\begin{equation}
z_{it} = \argmax_{k}\, \frac{1}{3}\sum_{r=1}^{3} p^{(r)}_{ikt}.
\label{eq:labels}
\end{equation}

\subsection{Flow evidence for training the networks}\label{sec:crossfit}
The fusion networks learn from the flow evidence of the annotated hearts and are applied to the evidence of a new heart. If the training evidence is correct more often than that of a new heart, the networks learn to copy it and repeat its errors in a new heart. Three steps prevent this.

\paragraph{Cross-fitting} A classifier gives the expert's compartment more often in the hearts it was trained on than in a new heart (Section~\ref{sec:res_evidence}; Fig.~\ref{fig:evidence}c). FlowAtlas therefore computes the evidence of annotated heart $a$ with a classifier $f^{(-a)}$ trained on the other $A-1$ annotated hearts (Fig.~\ref{fig:overview}b), as in stacked generalization~\citep{wolpert1992stacked,chernozhukov2018double}. A new heart receives its evidence from the classifier $f$ trained on all $A$ annotated hearts.

\paragraph{Tempering} The probabilities of $f$ can be more or less confident than those of the classifiers $f^{(-a)}$. To cover both cases, the evidence of each training example is raised to a random power between 0.61 and 1.65 and renormalized, which sharpens it (power above 1) or flattens it (power below 1)~\citep{guo2017calibration}.

\paragraph{Withholding} In half of the training examples, chosen at random, the evidence is replaced by equal probabilities for all compartments ($1/K$ at every voxel), which carry no information. The networks must then partition these examples from the mask alone~\citep{neverova2016moddrop}, so they remain able to partition from anatomy where the evidence of a new heart is uninformative.

\subsection{Fitting, partitioning and implementation}\label{sec:settings}
Algorithm~\ref{alg:flowatlas} lists the steps. All annotated hearts are used for training, without a validation set: each classifier makes 40 passes over the voxels, and each fusion network 20,000 updates of four phases. With one annotated heart, no evidence can be cross-fitted for it, so FlowAtlas uses no flow evidence and partitions the mask from its anatomy alone. Tempering, withholding and random transformations are used only in training, not when a new heart is partitioned. One set of settings, chosen during the development of the method on the hearts of this study, is used for every heart, both categories and both inputs (Supplementary Table~2; Supplementary Methods S1). FlowAtlas is implemented in PyTorch~\citep{paszke2019pytorch} and trained with AdamW~\citep{loshchilov2019decoupled} and a one-cycle learning-rate schedule~\citep{smith2019super}.

\begin{algorithm}[!htbp]
\caption{FlowAtlas}
\label{alg:flowatlas}
\begin{algorithmic}[1]
\Statex \textbf{Fitting to $A$ annotated hearts of one category}
\Statex With $A = 1$, no classifier is trained and the evidence is uniform.
\State compute the flow signatures of every annotated heart (Eqs.~\eqref{eq:smoothing}--\eqref{eq:signature})
\For{$a = 1, \dots, A$}
  \State train classifier $f^{(-a)}$ on the voxels of the annotated hearts other than $a$
  \State $\be^{(a)}_i \gets f^{(-a)}\bigl(\bs^{(a)}_i\bigr)$ for every voxel $i$ of heart $a$ \Comment{cross-fitted evidence}
\EndFor
\State train classifier $f$ on the voxels of all annotated hearts
\For{$r = 1, 2, 3$}
  \State train network $r$ to map $\bigl(\Pt^{(a)}, \be^{(a)}\bigr)$ to the expert labels of heart $a$ at phase $t$, for all $a$ and $t$, with tempered and withheld evidence
\EndFor
\Statex \textbf{Partition of a new heart}
\State compute its flow signatures; $\be_i \gets f(\bs_i)$ (Eq.~\eqref{eq:evidence})
\For{$t = 1, \dots, N_t$}
  \State $p^{(r)}_{ikt} \gets$ output of network $r$ for $(\Pt, \be)$, $r = 1, 2, 3$
  \State $z_{it} \gets \argmax_k \tfrac{1}{3}\sum_r p^{(r)}_{ikt}$ for $i \in \Pt$ (Eq.~\eqref{eq:labels})
\EndFor
\end{algorithmic}
\end{algorithm}

\section{Experiments}\label{sec:experiments}

\subsection{Participants, imaging and inputs}\label{sec:data}
The study uses the 12 patients of \citet{hans2026smurf}: four with structurally normal hearts (median age 13.3~years, range 12.1--14.3) and eight with single-ventricle hearts after Fontan palliation (median age 18.8~years, range 0.4--35.6). All examinations were clinically indicated and acquired under a protocol approved by the institutional review board, with informed consent or assent as applicable. Ferumoxytol-enhanced 4D flow MRI~\citep{kollar2022ferumoxytol} was acquired on one 1.5~T scanner (Aera, Siemens Healthineers, Erlangen, Germany), with an acquired voxel size of $1.8\times1.75\times1.75$ or $2.8\times2.5\times2.5$\,mm$^3$ set by body surface area, a temporal resolution of 37.7--58.1~ms and a velocity encoding of 150--200~cm\,s$^{-1}$; \citet{hans2026smurf} give the full protocol. In the figures, end-diastole is the phase at which the left or single ventricle of the expert annotation has its largest volume.

As described by \citet{hans2026smurf}, a pediatric cardiologist annotated every cardiac phase in iTFlow~\citep{itflow_cardio_flow_design} by correcting a semi-automatic segmentation, so the annotation follows each compartment through the cycle. It covers the heart and the great vessels in normal hearts, and the atrium, the single ventricle, the cavopulmonary connection with its conduit and the aortic arch in Fontan hearts. We call these annotations expert compartments. Hearts are numbered within each category (Supplementary Table~3); in Fontan heart 5, the compartments are arranged as the mirror image of those of the other hearts.

The experiments use two inputs. The main experiments use the expert-mask input: the expert mask, which is the union of the expert compartments at each phase, and the clinical velocity, exported from Tempus Pixel Cardio~\citep{tempus_pixel} after its standard background phase correction. Every method thus receives the outer surface of the annotation, so these experiments measure the partition, not the segmentation of the blood pool. Mask and velocity lie on the native 4D flow MRI grid, with a spacing of 1.75--2.75~mm (Supplementary Table~3; Supplementary Methods S2). The second input, the SMURF input, is the mask and velocity that SMURF reconstructs automatically from the acquired images, without labels~\citep{hans2026smurf}. These masks are independent of the expert annotation: they cover 62--92\% of the annotated blood and include vessels outside the expert's region of interest.

\subsection{Comparison methods}\label{sec:baselines}
We compare FlowAtlas with two methods that work with a few annotated hearts: nnU-Net, a self-configuring segmentation network, and ANTs multi-atlas, which registers the annotated hearts to the new heart and fuses their labels. Both receive the masks, velocities and annotated hearts that FlowAtlas receives, and both run with their published code (Supplementary Methods S3). In the main comparison, no method reads the magnitude image, because the mask and the velocity are the two inputs of the hemodynamic analysis (Section~\ref{sec:evaluation}); Supplementary Results S7 adds the image as a control.

\paragraph{nnU-Net} This comparison asks whether a network trained end to end on the mask and the velocity of each phase matches the two stages of FlowAtlas. nnU-Net~\citep{isensee2021nnunet} configures a U-Net and its training from the data. We use version 2.8.1 with the three-dimensional full-resolution configuration and its default training of 1000 epochs of 250 steps. Each phase of each annotated heart is one training case with four channels: the mask and the three velocity components inside the mask, divided by the 90th percentile of the speed over the mask. With the expert-mask input, nnU-Net configures a U-Net with the levels, channels and 5.6 million parameters of one fusion network of FlowAtlas. Each voxel of the mask takes the compartment of highest predicted probability.

\paragraph{ANTs multi-atlas} This comparison asks whether transferring labels by registration suffices. Every annotated heart is registered to the new heart at every phase with the symmetric diffeomorphic registration of ANTs~\citep{avants2008symmetric,avants2011reproducible}, version 2.6.5. The registration matches the masks and a flow-weighted image, the speed inside the mask divided by its 90th percentile. Joint label fusion~\citep{wang2013multi} combines the transferred labels with its default settings. All annotated hearts are mirrored left to right when, after affine registration at the first phase, their mirror images match the mask of the new heart better on average.

\subsection{Evaluation protocol and metrics}\label{sec:evaluation}
\paragraph{Leave-one-heart-out} Each heart in turn is held out and partitioned with the other hearts of its category as annotated hearts, three for a normal and seven for a Fontan heart. All phases of a heart stay on one side of this split, and the expert labels of the held-out heart do not enter its partition. The three methods share this protocol.

\paragraph{Agreement with expert compartments} We compare compartments on $C_t = \Pt \cap G_t$, the voxels that lie in both the input mask and the expert annotation $G_t$; for the expert mask, $C_t = G_t$. For each compartment and phase we compute the Dice coefficient. We average it over phases and then over compartments, so that every compartment counts equally, and call the result the compartment-averaged Dice, or Dice where no compartment is named. Its mean over the hearts of a category is the mean Dice. Because all methods label the same mask, their partitions share its outer surface and differ only in where they place the interfaces between compartments. A second metric, the interface distance, measures this placement. It is the average symmetric distance between the interfaces of a partition and of the expert annotation, reported with its 95th percentile (Supplementary Methods S4). The supplementary material adds the surface distances of whole compartments~\citep{taha2015metrics,nikolov2021clinically}.

\paragraph{Hemodynamics} From the compartments and the velocity we compute, at every phase, the volume and the kinetic energy of each compartment and the net flow between connected compartments (Supplementary Methods S5). For the net flow, we displace the blood of each voxel by its velocity over one phase interval and count the volume that passes into the neighboring compartment, in both directions. The net flow therefore includes the motion of the interface between the two phases. Each connection that we report passes through a valve, at the interface of the two compartments. As valve tracking does~\citep{westenberg2008mitral}, we also compute the flow through each valve relative to its moving plane. The valve plane passes through the centroid of the interface, and its normal is the mean normal of the interface. The valve flow is the flux of the velocity through the interface relative to this plane, and the forward volume per beat is the positive valve flow integrated over the cycle (Supplementary Methods S5). We compare each curve with the curve from expert compartments by the mean absolute difference over the cycle, as a percentage of the mean magnitude of the expert-derived curve. Both curves use the same velocity and the same mask, so their difference measures where a method places the interfaces. We also compare the ejection fractions of the 16 ventricles, the forward volumes of the 32 valves, and the position and orientation of the valve planes. All volumes are those of the annotated blood pool on the grid of the 4D flow data.

\paragraph{Statistical analysis} The unit of analysis is the heart. With four normal and eight Fontan hearts, the text reports the mean of each category, and the supplementary material gives the value of every heart (Supplementary Tables~5, 6, 8 and~9). FlowAtlas is compared with each other method by the paired differences over the 12 hearts, of which we report the mean and the number of hearts in which FlowAtlas has the higher agreement. The supplementary material gives the 95\% confidence interval and the two-sided exact Wilcoxon signed-rank test of these comparisons, and the median differences (Supplementary Methods S4; Supplementary Tables~4, 16 and~18).

\paragraph{Repeated fits} Each training run depends on its random seed, which sets the initial weights, the order of the training examples and the data augmentation. To measure this variation, we fit FlowAtlas and each of its variants (Section~\ref{sec:studies}) three times for every held-out heart, with different random seeds, and train nnU-Net twice with the expert-mask input. Values are those of the first fit and of the first training, so that tables, figures and hemodynamic quantities refer to one set of partitions. Where a value is the mean of the three fits, the text says so. Supplementary Results S8 reports the variation over fits.

\subsection{Ablations and further experiments}\label{sec:studies}
\paragraph{Flow evidence alone} We first evaluate the flow evidence by itself. For every held-out heart, the classifier trained on the other hearts of its category assigns each voxel the compartment of largest evidence. This compartment is compared with the label of the voxel, the compartment that the expert assigns to it most often over the cycle (Section~\ref{sec:evidence}). We report the percentage of voxels on which the two agree and the same percentage in the hearts that trained the classifier. To find what the evidence rests on, we train the same classifier on parts of the signature. The parts are the velocity without the occupancy, the speed over the cycle, the velocity vector averaged over the cycle, and the occupancy alone. As a reference without flow, we train it on the position of the voxel relative to the center of the blood pool, which we call the position classifier (Supplementary Methods S4).

\paragraph{Parts of FlowAtlas} Each variant changes or removes one part of FlowAtlas. One variant tests the premise: networks that read the mask alone, which we call the shape-only variant (``shape-only'' in tables and figures). It is evaluated with both inputs (Section~\ref{sec:res_flow}). Five further variants test the design: networks that read the flow signatures in place of the evidence, evidence that is not cross-fitted, evidence that is never withheld, signatures that are not augmented, and a single network. We also halve and double the two settings of the flow signature (Supplementary Methods S4; results in Supplementary Results S9). As a further control, we train nnU-Net without mirroring, because its default augmentation mirrors the grid but not the velocity vectors. Further controls change its input channels: to the mask alone, to the mask with the magnitude image, and to the mask with the velocity and the magnitude image (Supplementary Methods S3; results in Supplementary Results S7).

\paragraph{Number of annotated hearts} The number of annotated hearts is varied from one to all. We draw three random orderings of the hearts of each category; for each number $A$, the annotated hearts are the first $A$ hearts of each ordering, without the held-out heart. All methods use the same subsets. FlowAtlas and the shape-only variant are fitted for every number, which gives pairs of fits that differ in the flow evidence alone. nnU-Net and ANTs multi-atlas are run with one, two and all annotated hearts and, in Fontan hearts, with four (Supplementary Methods S4).

\paragraph{SMURF input and perturbed inputs} We repeat the leave-one-heart-out experiment with the SMURF input for all hearts. Two further experiments are reported in Supplementary Results S10: we perturb the mask and the velocity of the held-out heart and keep the fitted models, and we fit the models to hearts with the expert-mask input and apply them to the SMURF input of the held-out heart (Supplementary Methods S4).

\paragraph{Computational cost} We record the time to fit each method and to partition a heart (Supplementary Methods S6).

\section{Results}\label{sec:results}

We first test how well the flow of a voxel alone identifies its compartment (Section~\ref{sec:res_evidence}), then what this flow evidence adds to the anatomy of the blood pool (Section~\ref{sec:res_flow}) and how FlowAtlas compares with nnU-Net and ANTs multi-atlas (Section~\ref{sec:res_accuracy}). We then reduce the number of annotated hearts (Section~\ref{sec:res_atlas}) and compare the hemodynamic quantities (Section~\ref{sec:res_physiology}) and the computational cost (Section~\ref{sec:res_cost}). Supplementary Results S8--S10 report the variation between fits, the effect of each part of FlowAtlas and the results with perturbed inputs. Where a pair of values is given, such as 0.989 and 0.961, the first is for normal and the second for Fontan hearts.

\subsection{Flow alone identifies the compartment of most voxels}\label{sec:res_evidence}
\begin{figure*}[!htbp]
  \centering
  \includegraphics[width=\textwidth]{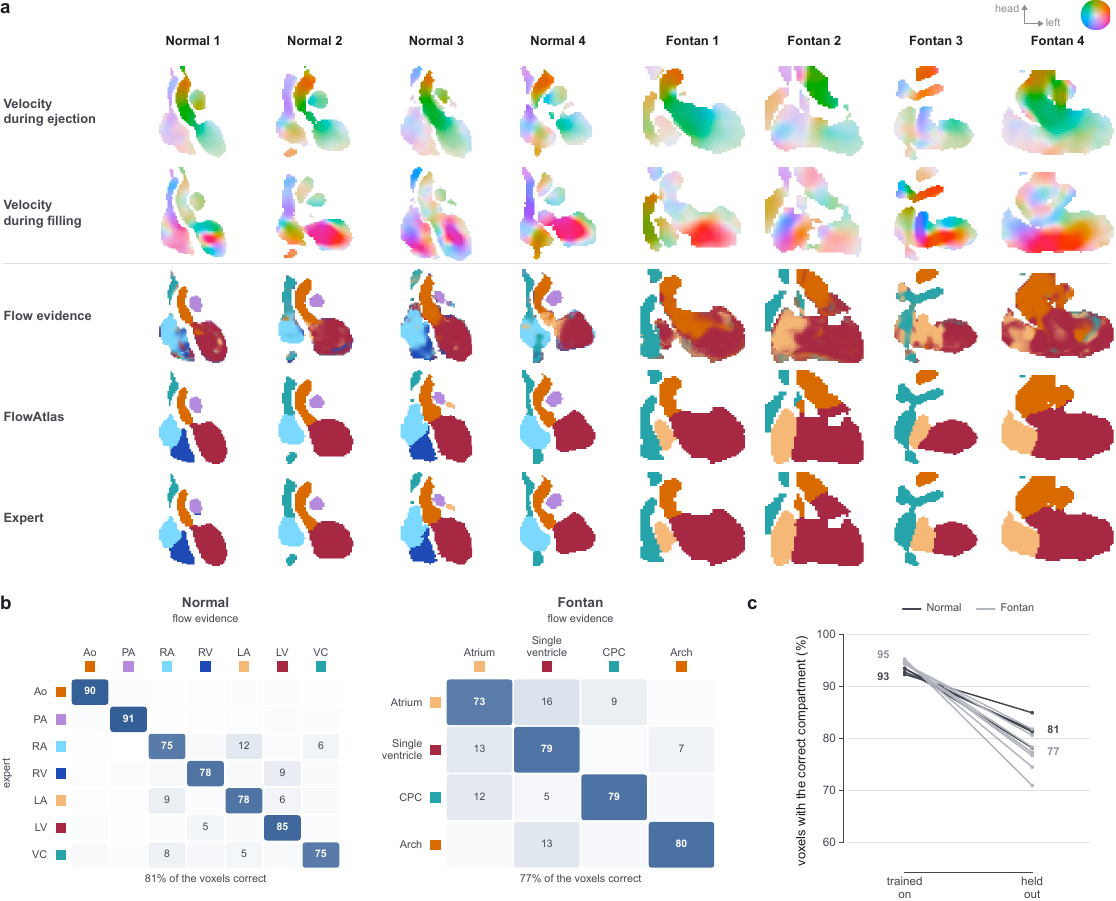}
  \caption{Flow evidence in held-out hearts (expert-mask input; $n = 4$ normal and $n = 8$ Fontan hearts). (a) One coronal slice per heart, through the largest blood-pool area, for the four normal hearts and Fontan hearts 1--4; the arrows give the orientation. Rows 1 and 2: normalized velocity (Eq.~\eqref{eq:velocity}) at the phase of largest speed during ejection and during filling; hue shows the in-plane direction, as on the disc, and color strength the magnitude. Row 3: flow evidence in the end-diastolic mask, shown by mixing the compartment colors by their probabilities. Rows 4 and 5: FlowAtlas and expert compartments at end-diastole. (b) Flow evidence alone: voxels of each expert compartment (rows) by the compartment with the highest flow evidence (columns), in percent of the row, over the held-out hearts; values below 4.5\% are not shown. Below each matrix: percentage of correct voxels, averaged over hearts. (c) Percentage of correct voxels in the hearts used to train each classifier and in its held-out heart; one line per classifier; numbers: means over classifiers. Compartment colors as in Fig.~\ref{fig:overview}. Ao: aorta; PA: pulmonary artery; RA, LA: right and left atrium; RV, LV: right and left ventricle; VC: venae cavae; CPC: cavopulmonary connection; Arch: aortic arch.}
  \label{fig:evidence}
\end{figure*}

In held-out hearts, the flow evidence alone labels 81\% of the voxels of normal hearts and 77\% of Fontan hearts correctly, against 14\% and 25\% for a uniform guess (Fig.~\ref{fig:evidence}a,b). The evidence reflects flow patterns that recur among the hearts of a category: during ejection, the fastest blood passes through the aorta in normal hearts and the aortic arch in Fontan hearts, and during filling, blood enters the ventricles from the atria.

Nearly all of this accuracy comes from the velocity (Supplementary Table~15). Trained on the velocity alone, the classifier is correct for 80\% and 76\% of the voxels; trained on the occupancy alone, that is, on whether the voxel holds blood over the cycle, for 26\% and 36\%. Both the direction and the timing of the flow matter. Trained on the speed over the cycle, which ignores direction, the classifier is correct for 57\% and 65\%; trained on the velocity averaged over the cycle, which ignores timing, for 39\% and 52\%.

Flow also identifies compartments where position identifies them poorly. In Fontan heart 5, whose compartments are arranged as the mirror image of those of the other hearts, the same classifier trained on only the position of each voxel (the position classifier) is correct for 55\% of the voxels; the flow evidence is correct for 82\%.

The classifier is more accurate in the hearts it was trained on, 93\% and 95\%, than in held-out hearts (Fig.~\ref{fig:evidence}c). For this reason, each annotated heart receives its flow evidence from a classifier trained without it (cross-fitting; Section~\ref{sec:crossfit}).

\subsection{Flow evidence helps most where anatomy alone agrees least with the expert}\label{sec:res_flow}
\begin{figure*}[!htbp]
  \centering
  \includegraphics[width=\textwidth]{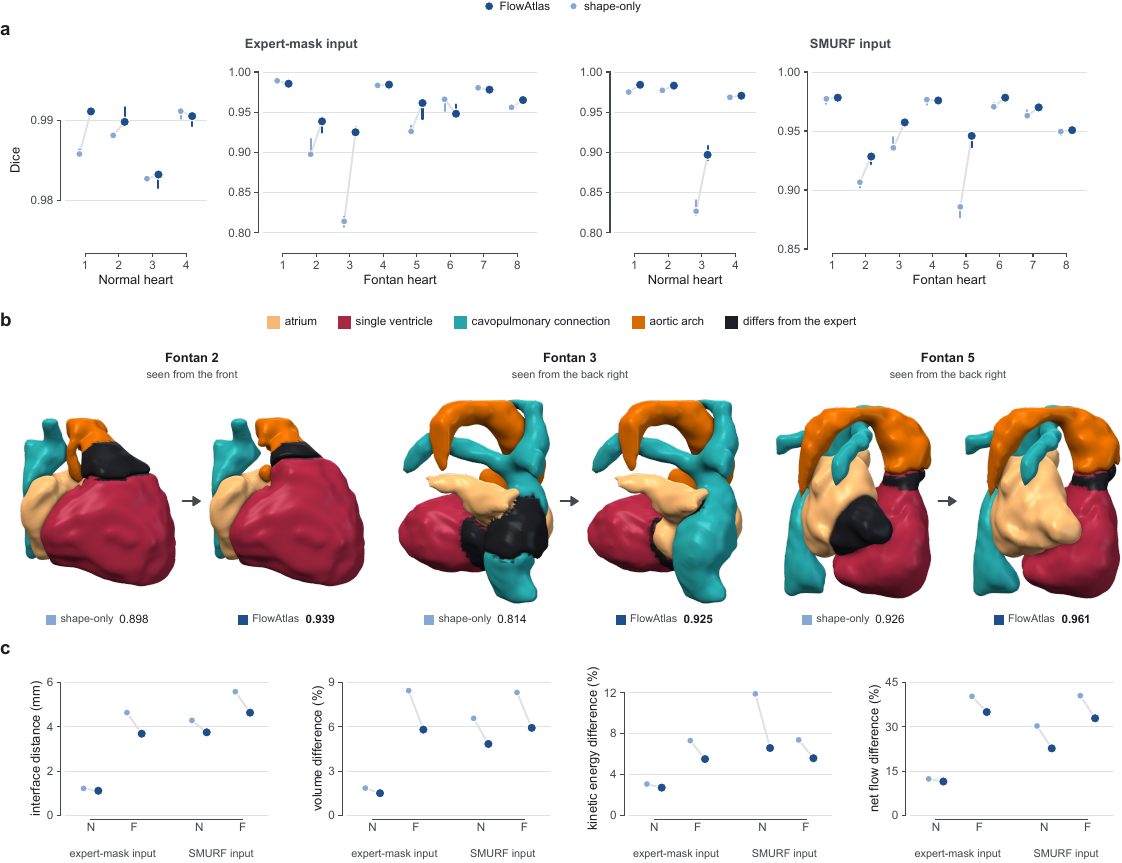}
  \caption{What the flow evidence adds: FlowAtlas against the shape-only variant, whose networks see only the mask ($n = 4$ normal and $n = 8$ Fontan hearts). (a) Compartment-averaged Dice of every heart with the expert-mask input (left) and the SMURF input (right): first fit (symbols) and range over three fits (vertical lines); gray lines join the two values of a heart. Axis ranges differ between panels. (b) The three hearts whose Dice the flow evidence raises most, at end-diastole with the expert-mask input: shape-only variant (left of each arrow) and FlowAtlas (right). Black: voxels whose compartment differs from the expert's; numbers: compartment-averaged Dice (bold: higher). Each heart is seen from the side that best shows the corrected region; Supplementary Fig.~4 shows every heart in three planes. (c) Mean interface distance and difference from the expert-derived volume, kinetic energy and net-flow curves (defined as in Fig.~\ref{fig:physiology}), averaged over the normal (N) and Fontan (F) hearts, with each input.}
  \label{fig:flow}
\end{figure*}

To measure what the flow adds, we compare FlowAtlas with the shape-only variant, whose networks see only the mask (Section~\ref{sec:studies}). With expert masks, the flow evidence raises the mean Dice from 0.987 to 0.989 in normal hearts and from 0.939 to 0.961 in Fontan hearts (Table~\ref{tab:accuracy}; Fig.~\ref{fig:flow}a). Almost all of the gain comes from Fontan hearts 2, 3 and 5, the three hearts that the shape-only variant partitions worst. In Fontan heart 3, for example, the Dice rises from 0.814 to 0.925. These are also the Fontan hearts in which position is least informative: the position classifier is correct for 73\%, 79\% and 55\% of their voxels, against 82--87\% in the other five (Supplementary Table~15).

In these three hearts, the shape-only variant assigns whole regions to a neighboring compartment, and the flow evidence corrects these regions (Fig.~\ref{fig:flow}b; Supplementary Fig.~4). These errors are large, so the gain also shows in the 95th percentile of the interface distance, which reflects the largest errors: in Fontan hearts, it falls from 13.6 to 10.9~mm (Table~\ref{tab:accuracy}). The gain holds in all three fits, which differ only in their random seed: in Fontan hearts 2, 3 and 5, every fit of FlowAtlas is above every fit of the shape-only variant (Fig.~\ref{fig:flow}a; Supplementary Results S8).

With SMURF masks, which are reconstructed automatically and are less regular than expert masks, the flow evidence helps in almost every heart. Measured where the SMURF mask overlaps the annotation, the flow evidence raises the Dice in 11 of 12 hearts, from 0.937 to 0.959 and from 0.946 to 0.961. It also brings the net-flow curves (Section~\ref{sec:res_physiology}) closer to the expert-derived curves in 11 of 12 hearts (Fig.~\ref{fig:flow}c; Supplementary Table~4).

\begin{table*}[!htbp]
\centering
\caption{Agreement with the expert compartments (leave-one-heart-out). Mean over hearts of the compartment-averaged Dice (range over hearts in parentheses) and of the mean and 95th-percentile interface distance. Expert-mask input: expert mask and clinical velocity. SMURF input: mask and velocity reconstructed by SMURF without labels; agreement is measured where this mask overlaps the annotation. Shape-only: the shape-only variant, whose networks see only the mask. Each value comes from one fit; Supplementary Results S8 reports the variation over three fits. Bold: best mean. Normal: $n=4$ hearts, seven compartments; Fontan: $n=8$ hearts, four compartments. Supplementary Tables~5 and~6 give the values of every heart and Supplementary Tables~4 and~18 the paired comparisons.}
\label{tab:accuracy}
\renewcommand{\baselinestretch}{1.0}\footnotesize
\setlength{\tabcolsep}{4pt}
\begin{tabular}{@{}llccc@{}}
\toprule
 & & & \multicolumn{2}{c}{Interface distance (mm)} \\
\cmidrule(l){4-5}
Category & Method & Dice & Mean & 95th percentile \\
\midrule
\multicolumn{5}{@{}l}{\emph{Expert-mask input}} \\
\multirow{4}{*}{Normal} & FlowAtlas & \textbf{0.989} (0.983--0.991) & \textbf{1.1} & \textbf{3.4} \\
 & \hspace{1em}shape-only & 0.987 (0.983--0.991) & 1.2 & 4.1 \\
 & nnU-Net & 0.986 (0.983--0.989) & 1.3 & 4.1 \\
 & ANTs multi-atlas & 0.975 (0.964--0.980) & 2.3 & 7.0 \\
\cmidrule{1-5}
\multirow{4}{*}{Fontan} & FlowAtlas & \textbf{0.961} (0.925--0.985) & \textbf{3.7} & \textbf{10.9} \\
 & \hspace{1em}shape-only & 0.939 (0.814--0.989) & 4.6 & 13.6 \\
 & nnU-Net & 0.936 (0.783--0.969) & 5.4 & 19.1 \\
 & ANTs multi-atlas & 0.861 (0.780--0.910) & 9.7 & 27.3 \\
\midrule
\multicolumn{5}{@{}l}{\emph{SMURF input}} \\
\multirow{4}{*}{Normal} & FlowAtlas & \textbf{0.959} (0.897--0.984) & \textbf{3.8} & 14.4 \\
 & \hspace{1em}shape-only & 0.937 (0.827--0.977) & 4.3 & 15.2 \\
 & nnU-Net & 0.951 (0.890--0.978) & 4.4 & 20.1 \\
 & ANTs multi-atlas & 0.951 (0.902--0.970) & 4.0 & \textbf{13.5} \\
\cmidrule{1-5}
\multirow{4}{*}{Fontan} & FlowAtlas & \textbf{0.961} (0.928--0.978) & \textbf{4.6} & \textbf{12.5} \\
 & \hspace{1em}shape-only & 0.946 (0.886--0.977) & 5.6 & 14.1 \\
 & nnU-Net & 0.945 (0.851--0.979) & 4.9 & 15.5 \\
 & ANTs multi-atlas & 0.900 (0.800--0.948) & 8.8 & 26.4 \\
\bottomrule
\end{tabular}
\end{table*}

\subsection{FlowAtlas agrees more closely with the expert than nnU-Net and ANTs multi-atlas}\label{sec:res_accuracy}
\begin{figure*}[!htbp]
  \centering
  \includegraphics[width=\textwidth]{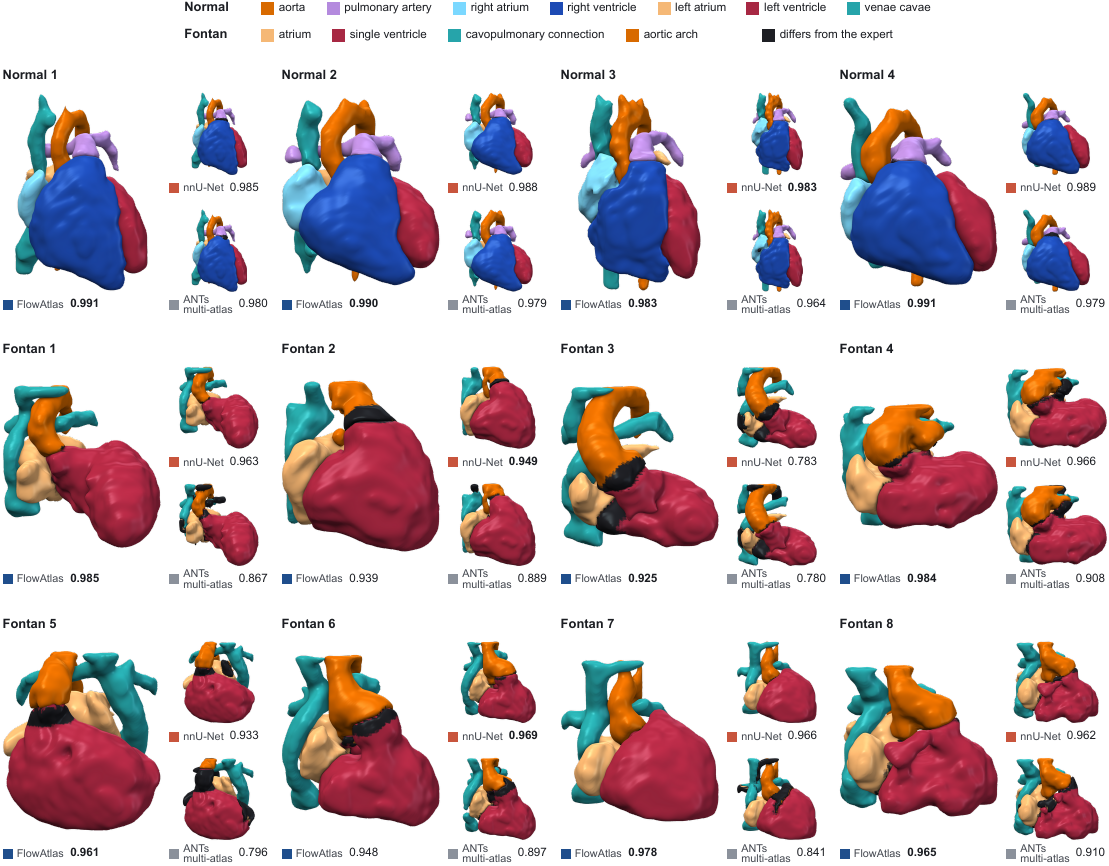}
  \caption{Partition of every heart at end-diastole, seen from the front, with the expert-mask input: FlowAtlas (large), nnU-Net and ANTs multi-atlas (small). Black: voxels whose compartment differs from the expert's. Numbers: compartment-averaged Dice; squares: method colors as in Fig.~\ref{fig:accuracy}; bold: highest for the heart (two values in Normal~3, which are equal to three decimals). For display, pieces smaller than 5\% of the largest piece of a compartment are hidden. Supplementary Fig.~1 shows the partitions with the SMURF input.}
  \label{fig:gallery}
\end{figure*}

\begin{figure*}[!htbp]
  \centering
  \includegraphics[width=\textwidth]{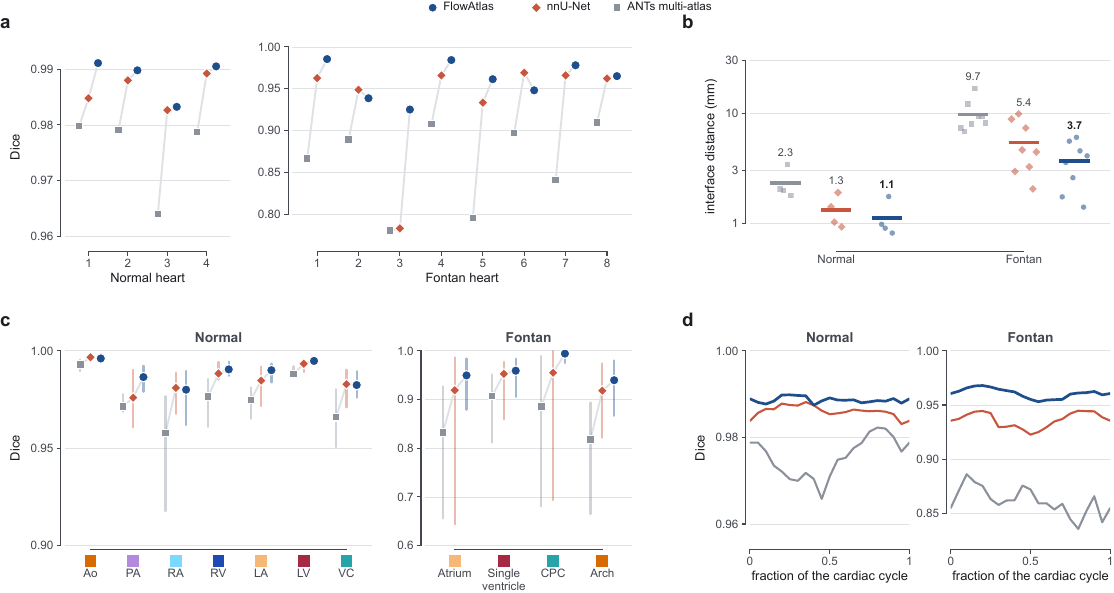}
  \caption{Agreement of FlowAtlas, nnU-Net and ANTs multi-atlas with the expert (expert-mask input; $n = 4$ normal and $n = 8$ Fontan hearts). (a) Compartment-averaged Dice of every heart; gray lines join the three methods of a heart. (b) Mean interface distance of every heart (symbols) and its mean over hearts (horizontal lines and numbers; bold: smallest), on a logarithmic axis. (c) Dice of each compartment: mean (symbols) and range over hearts (vertical lines). (d) Compartment-averaged Dice over the cardiac cycle, averaged over hearts; 0 is the first phase, at the start of ejection. Axis ranges differ between the categories. Ao: aorta; PA: pulmonary artery; RA, LA: right and left atrium; RV, LV: right and left ventricle; VC: venae cavae; CPC: cavopulmonary connection; Arch: aortic arch.}
  \label{fig:accuracy}
\end{figure*}

Given the same masks and velocities, FlowAtlas has the highest mean Dice and the smallest mean interface distance of the three methods in both categories (Table~\ref{tab:accuracy}; Figs.~\ref{fig:gallery} and~\ref{fig:accuracy}a,b). With expert masks, its mean Dice is 0.989 and 0.961, against 0.986 and 0.936 for nnU-Net and 0.975 and 0.861 for ANTs multi-atlas. It is above nnU-Net in 10 of 12 hearts and above ANTs multi-atlas in all 12 (Supplementary Table~18). Each of its three fits has a higher mean Dice than each of the two trainings of nnU-Net in both categories (Supplementary Results S8). Its remaining errors lie mostly along the interfaces between compartments (Fig.~\ref{fig:gallery}). Its interfaces lie on average 1.1~mm from the expert's in normal hearts, about half a voxel, and 3.7~mm in Fontan hearts.

FlowAtlas and nnU-Net differ most in Fontan heart 3, the hardest heart for all three methods: its Dice is 0.925 for FlowAtlas, 0.783 for nnU-Net and 0.780 for ANTs multi-atlas. There, nnU-Net labels 46\% of the cavopulmonary connection as atrium, whereas FlowAtlas labels 5\% (Fig.~\ref{fig:gallery}).

FlowAtlas has a higher mean Dice than nnU-Net in all four Fontan compartments and in four of the seven normal compartments (Fig.~\ref{fig:accuracy}c; Supplementary Table~8). The largest differences are in the cavopulmonary connection, 0.994 against 0.955, and in the Fontan atrium, 0.950 against 0.919. The lowest Dice of FlowAtlas for any compartment of any heart is 0.867, against 0.644 for nnU-Net. Over the cardiac cycle, the mean Dice of FlowAtlas stays between 0.987 and 0.990 and between 0.953 and 0.968 (Fig.~\ref{fig:accuracy}d).

Adding the velocity does not raise the mean Dice of nnU-Net. Trained on the mask alone, it reaches 0.986 and 0.941, against 0.986 and 0.936 with the velocity, and the shape-only variant of FlowAtlas reaches 0.987 and 0.939 (Table~\ref{tab:accuracy}; Supplementary Table~16). With all annotated hearts, the difference between FlowAtlas and nnU-Net therefore comes from the flow evidence.

Two further controls change nnU-Net (Section~\ref{sec:studies}). Trained without random mirroring of the training images, its Dice in the mirrored Fontan heart 5 falls from 0.933 to 0.667 (Supplementary Methods S3). Given the mask and the magnitude image as input channels, its mean Dice in Fontan hearts rises from 0.936 to 0.959, close to the 0.961 of FlowAtlas, which reads no image (Supplementary Results S7).

With SMURF masks, which need no expert segmentation of the new heart, FlowAtlas again has the highest mean Dice where the SMURF mask overlaps the annotation: 0.959 and 0.961, against 0.951 and 0.945 for nnU-Net and 0.951 and 0.900 for ANTs multi-atlas (Table~\ref{tab:accuracy}; Supplementary Figs.~1 and~2).

\begin{figure*}[!htbp]
  \centering
  \includegraphics[width=\textwidth]{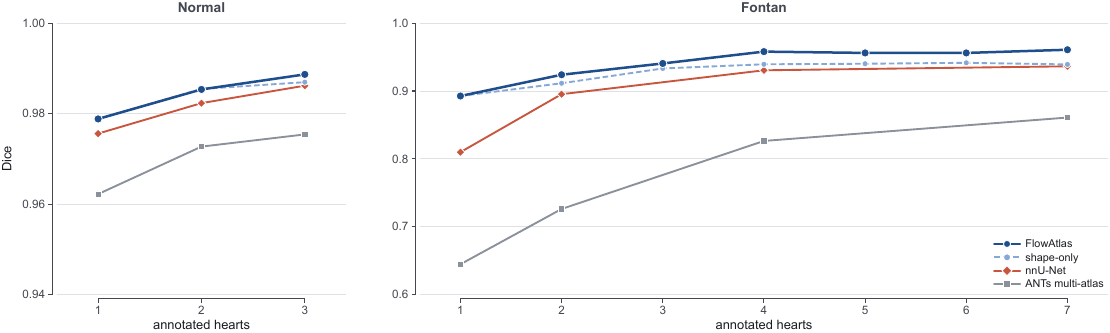}
  \caption{Mean Dice against the number of annotated hearts (expert-mask input; $n = 4$ normal and $n = 8$ Fontan hearts). Each point averages the compartment-averaged Dice over the held-out hearts and over up to three random subsets of annotated hearts. Symbols mark the numbers at which a method was run; lines only connect them. Dashed: the shape-only variant. With one annotated heart, FlowAtlas uses no flow evidence and coincides with the shape-only variant. The rightmost points use all annotated hearts, as in Table~\ref{tab:accuracy}. Axis ranges differ between the categories.}
  \label{fig:requirements}
\end{figure*}

\subsection{FlowAtlas keeps the highest mean Dice with fewer annotated hearts}\label{sec:res_atlas}
With fewer annotated hearts, FlowAtlas keeps the highest mean Dice of the three methods at every number for which all three were run (Fig.~\ref{fig:requirements}; Supplementary Table~11). With a single annotated heart, no flow evidence can be cross-fitted, so FlowAtlas uses none and partitions from the anatomy alone (Section~\ref{sec:settings}). It still reaches 0.979 and 0.893, against 0.976 and 0.810 for nnU-Net and 0.962 and 0.645 for ANTs multi-atlas. This advantage comes from the fusion networks and their training (Sections~\ref{sec:fusion} and~\ref{sec:baselines}). With four annotated Fontan hearts, FlowAtlas reaches 0.958, above nnU-Net trained on all seven (0.936).

Up to the seven available, more annotated hearts do not replace the flow evidence. From four to seven annotated Fontan hearts, the shape-only variant stays between 0.939 and 0.942, while FlowAtlas reaches 0.956 to 0.961. In Fontan hearts 2, 3 and 5, FlowAtlas is above the shape-only variant in 37 of 44 pairs of fits trained on the same annotated hearts.

\subsection{FlowAtlas gives the hemodynamic curves closest to the expert-derived curves}\label{sec:res_physiology}
\begin{figure*}[!htbp]
  \centering
  \includegraphics[width=\textwidth]{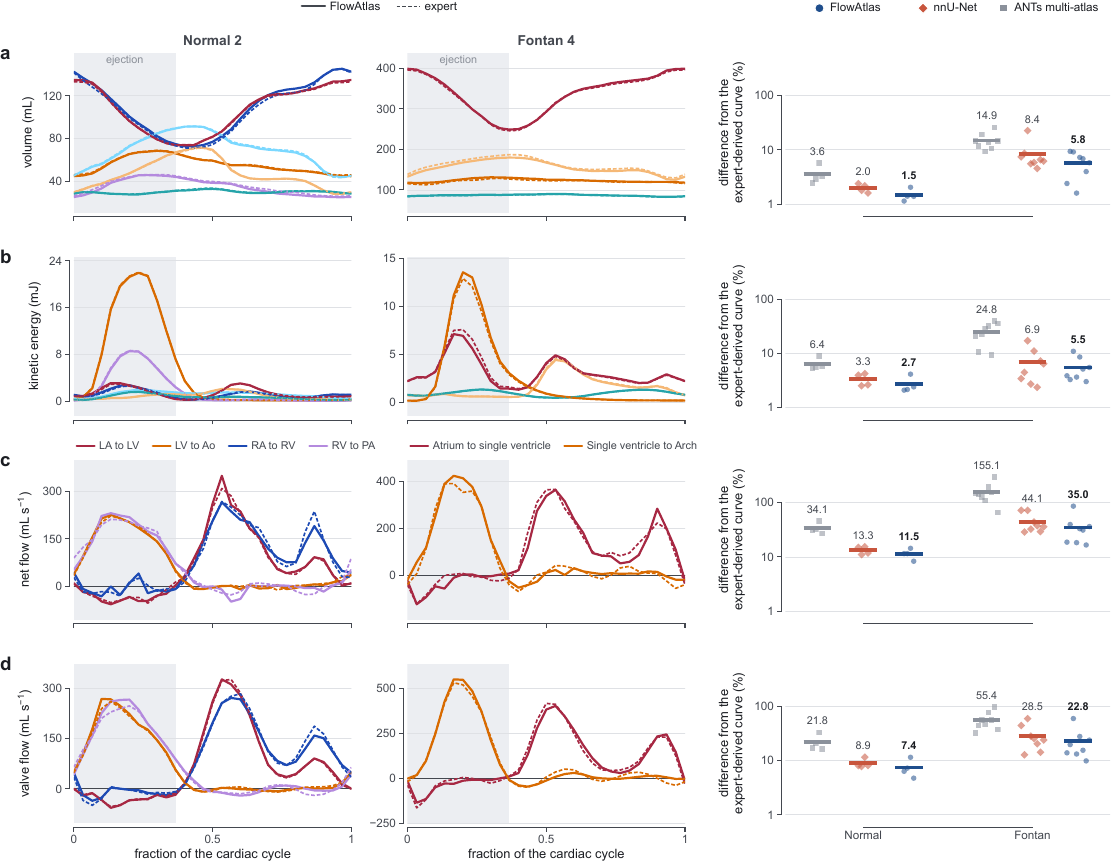}
  \caption{Hemodynamic curves from the compartments (expert-mask input). (a) Volume and (b) kinetic energy of each compartment, (c) net flow between connected compartments and (d) valve flow, the flux through their interface relative to the moving valve plane, over the cardiac cycle in Normal~2 and Fontan~4, the hearts of Fig.~\ref{fig:overview}. Solid: FlowAtlas compartments; dashed: expert compartments; both with the same velocity. Curves take the color of the compartment, and flows the color of the receiving compartment; net flow and valve flow are positive in the direction named in the legend above (c). Gray band: ejection, from the first phase to the phase of smallest ventricular volume. Right: mean absolute difference between the curves of each method and the expert-derived curves, as a percentage of the mean magnitude of the expert-derived curve, averaged over compartments or connections; symbols: hearts ($n = 4$ normal, $n = 8$ Fontan); horizontal lines and numbers: means (bold: smallest); logarithmic axes. Supplementary Fig.~3 shows the volume curves of every heart. Compartment colors as in Fig.~\ref{fig:overview}. Ao: aorta; PA: pulmonary artery; RA, LA: right and left atrium; RV, LV: right and left ventricle; Arch: aortic arch.}
  \label{fig:physiology}
\end{figure*}

A 4D flow analysis uses the volumes, kinetic energies and flows of the compartments, not their Dice. With expert masks, the curves of FlowAtlas are on average the closest of the three methods to the expert-derived curves, for each quantity in both categories (Fig.~\ref{fig:physiology}; Supplementary Table~13). Its volume curves differ from them by 1.5\% and 5.8\%, against 2.0\% and 8.4\% for nnU-Net, and its kinetic energy curves by 2.7\% and 5.5\%, against 3.3\% and 6.9\%. The shape-only variant differs by 1.8\% and 8.5\% in volume and by 3.1\% and 7.3\% in kinetic energy.

The ejection fraction from FlowAtlas differs from the expert-derived value by $0.0 \pm 0.7$ percentage points in normal and $-0.9 \pm 2.9$ in Fontan hearts (FlowAtlas minus expert, mean $\pm$ standard deviation). For nnU-Net, the differences are $0.0 \pm 1.0$ and $-1.4 \pm 5.3$, and for ANTs multi-atlas $+2.0 \pm 5.5$ and $+2.4 \pm 7.7$ (Supplementary Table~14). The largest absolute difference in any ventricle is 7.0 points for FlowAtlas, against 12.8 for nnU-Net and 17.2 for ANTs multi-atlas.

The net-flow curves of FlowAtlas differ from the expert-derived curves by 11.5\% and 35.0\%, against 13.3\% and 44.1\% for nnU-Net and 34.1\% and 155.1\% for ANTs multi-atlas (Fig.~\ref{fig:physiology}c; Supplementary Table~13; Supplementary Methods S5). For every method, these differences are larger than those of volume and kinetic energy. Net flow is computed from the blood that crosses an interface within one phase interval, whereas volume and kinetic energy are summed over whole compartments, so errors at the interfaces weigh more in net flow.

With expert masks, most of the difference in net flow comes from the motion of the interfaces between phases, not from the flow through them. The flux of the velocity through the interfaces of FlowAtlas at single phases differs from the expert-derived flux by 5.1\% and 11.4\%, against 5.7\% and 12.5\% for nnU-Net and 12.1\% and 26.6\% for ANTs multi-atlas. The valve flow also accounts for the motion of the valve plane (Fig.~\ref{fig:physiology}d). Its curves differ from the expert-derived curves by 7.4\% and 22.8\% for FlowAtlas, against 8.9\% and 28.5\% for nnU-Net and 21.8\% and 55.4\% for ANTs multi-atlas. The net flow accounts for the motion of every voxel of the interface, so it changes with each voxel that a partition labels differently from one phase to the next (Supplementary Results S11). The valve planes of FlowAtlas differ from those of the expert by 1.3~mm in position and 3.8\textdegree{} in orientation in normal hearts, and by 4.4~mm and 12.2\textdegree{} in Fontan hearts. For nnU-Net, the distances are 1.5 and 6.7~mm, and for ANTs multi-atlas 2.3 and 8.2~mm (Supplementary Fig.~7). The forward volume per beat from FlowAtlas differs from the expert-derived volume by $+0.4 \pm 2.1$~mL in normal and $+1.4 \pm 4.8$~mL in Fontan hearts (FlowAtlas minus expert, mean $\pm$ standard deviation over the 16 valves of each category). For nnU-Net, the differences are $+1.1 \pm 2.2$ and $+1.2 \pm 8.7$~mL, and for ANTs multi-atlas $+5.4 \pm 5.0$ and $+3.9 \pm 9.6$~mL. The largest absolute difference at any valve is 12.9~mL for FlowAtlas, against 30.4~mL for nnU-Net and 21.8~mL for ANTs multi-atlas (Supplementary Table~19).

With SMURF masks, FlowAtlas again gives the closest volume, kinetic energy and net-flow curves of the three methods on average, in both categories (Supplementary Table~13).

\subsection{FlowAtlas fits in minutes and partitions a heart in about a second}\label{sec:res_cost}
Fitting FlowAtlas takes 17--30~min on one graphics processing unit, and partitioning a new heart takes less than one second (Table~\ref{tab:cost}; Supplementary Methods S6). nnU-Net takes 1.5--2.6~h to train and 6~s per heart; ANTs multi-atlas needs no training but takes 7--34~min per heart. With the larger SMURF grids, FlowAtlas takes 21--37~min to fit and up to 1.2~s per heart.

\begin{table}[!htbp]
\centering
\caption{Computational cost (expert-mask input): number of network parameters, time to fit the models for one held-out heart and time to partition one heart. GPU: one graphics processing unit (NVIDIA H100, H200 or L40S); CPU: 16 processor cores.}
\label{tab:cost}
\small
\setlength{\tabcolsep}{5pt}
\begin{tabular}{@{}lccc@{}}
\toprule
Method & Parameters ($10^6$) & Fitting & Partition \\
\midrule
FlowAtlas & $3 \times 5.6$ & 17--30 min (GPU) & $<1$ s (GPU) \\
nnU-Net & 5.6 & 1.5--2.6 h (GPU) & 6 s (GPU) \\
ANTs multi-atlas & -- & -- & 7--34 min (CPU) \\
\bottomrule
\end{tabular}
\end{table}

\section{Discussion}\label{sec:discussion}

FlowAtlas rests on an asymmetry in what a few annotated hearts can teach. An annotated heart is one example of how the compartments are arranged, but it supplies tens of thousands of velocity histories, each labeled with its compartment. FlowAtlas learns the identity of a compartment from the many histories and leaves only the arrangement to the few examples of anatomy, so it needs the annotation of an atlas rather than that of a supervised network. Fontan heart 5 shows why this matters. Its compartments are arranged as the mirror image of those of the other hearts, so cues tied to position point the wrong way: nnU-Net trained without mirrored examples reaches a Dice of 0.667 in this heart. The timing and direction of the flow in a compartment follow its role in the circulation rather than its position, and FlowAtlas reaches 0.954 (mean of three fits).

Flow corrects the partitions that anatomy alone gets wrong. In most hearts with expert masks, the networks place the interfaces from the mask alone, and the flow evidence, one set of compartment probabilities per voxel computed from a velocity averaged over 4~mm, leaves them where they are. With these masks, its effect is concentrated in the Fontan hearts of least typical anatomy, where networks without it assign whole regions to a neighboring compartment. In Fontan heart 3, for example, it raises the Dice from 0.814 to 0.925 (Fig.~\ref{fig:flow}b). With the automatically reconstructed masks, it raises the Dice in 11 of 12 hearts. More annotated hearts do not take its place: from four to seven annotated Fontan hearts, the mean Dice of the shape-only variant stays near 0.94, below that of FlowAtlas at every number. The flow in a compartment reflects its role in the circulation, when it fills and ejects and where its blood goes, and this role stays recognizable where its shape and position are atypical.

The velocity alone is not enough; what matters is the form in which it reaches the networks. Two networks that received the raw velocity gained nothing from it. nnU-Net reads the velocity of each phase as image channels, and its mean Dice is no higher with them than without. Fusion networks that read the 80 entries of every signature, which span the cycle and are transformed together with the grid, do no better than networks that read the mask alone. With three to seven annotated hearts, these networks did not learn which of the 80 channels to use. The flow classifier does this before the networks: it condenses each signature into one probability per compartment, and cross-fitting gives the networks training evidence that is wrong as often as the evidence of a new heart. The same recipe, a classifier of the signal of single voxels, cross-fitted and fused with anatomy, may carry over to other images in which each voxel carries a time course or a physical signature, such as diffusion, perfusion or tissue motion, and in which annotations are scarce.

Overlap is not the end point of a 4D flow analysis. Compartments are a means to volumes, kinetic energies and flows, and a small difference in Dice can hide a larger one in these. In Fontan hearts, the mean Dice of FlowAtlas is 0.02 above those of nnU-Net and the shape-only variant (0.94), yet its volume curves differ from the expert-derived curves by 5.8\%, against 8.4\% and 8.5\%. An error at an interface moves blood between compartments at every phase, and Dice gives it little weight. Partitions for 4D flow analysis should therefore be judged by the quantities computed from them as well as by their overlap.

Together with SMURF~\citep{hans2026smurf}, which reconstructs the mask and the velocity without labels, FlowAtlas gives a path from the acquired images to compartment-resolved quantities that needs no manual segmentation of a new heart. Its cost is a few annotated hearts per category and less than 40~min of fitting. This matters in congenital heart disease, where each anatomy is rare and supervised networks have been trained on tens to hundreds of annotated studies~\citep{bustamante2023deep,recent_gall2026wholeheart}. A center can annotate a few hearts of a new category, such as another single-ventricle palliation, and analyze the rest of its cohort with the same pipeline.

\paragraph{Limitations} Three limitations bound these conclusions. First, the 12 hearts come from one center, one scanner and one ferumoxytol-enhanced protocol, were annotated by one cardiologist, and also served to develop the method; validation on an independent cohort with several centers, readers and protocols is the next step. Second, FlowAtlas returns the compartments of its annotation. The Fontan annotation has four, so quantities that need the parts of the cavopulmonary connection, such as the distribution of caval flow to the lungs, require annotations of those parts. Third, agreement with SMURF masks is measured only where they overlap the annotation; blood outside the expert's region of interest receives compartments that no expert has judged.

\section{Conclusion}
FlowAtlas partitions the blood pool of 4D flow MRI into anatomical compartments from a few annotated hearts. Its central idea is to learn what each compartment is from how its blood moves, which every annotated heart shows in many voxels, and to learn where the interfaces lie from the annotated anatomy, which few hearts provide. Given the same masks and velocities, it agrees more closely with the expert than nnU-Net and multi-atlas label fusion in normal and Fontan hearts, most clearly in abnormal hearts. This may make compartment-resolved 4D flow analysis feasible for rare congenital anatomies, for which large annotated datasets will not exist, and the same idea may apply wherever each voxel carries a physical signal over time.

\section*{CRediT authorship contribution statement}
\textbf{Atharva Hans:} Conceptualization, Methodology, Software, Validation, Visualization, Writing -- original draft, Writing -- review \& editing.
\textbf{Abhishek Singh:} Validation, Writing -- original draft, Writing -- review \& editing.
\textbf{Yue-Hin Loke:} Investigation, Validation, Writing -- review \& editing.
\textbf{Pavlos P.\ Vlachos:} Supervision, Validation, Writing -- review \& editing.

\section*{Code availability}
Code implementing FlowAtlas, the comparison methods and the analysis workflows is available from the corresponding authors upon reasonable request for academic use.

\section*{Declaration of generative AI and AI-assisted technologies in the manuscript preparation process}
During the preparation of this work the authors used Claude Opus 5 in order to assist with coding and writing. After using this tool, the authors reviewed and edited the content as needed and take full responsibility for the content of the published article.

\section*{Declaration of competing interest}
Atharva Hans and Pavlos P.\ Vlachos are employees of Eli Lilly and Company. The other authors declare no competing interests.

\section*{Acknowledgments}
Funding: This work was supported by Eli Lilly and Company.

\section*{Data availability}
The 4D flow MRI datasets analyzed in this study contain protected health information and cannot be made publicly available without institutional review board approval. De-identified derived data (blood-pool masks, compartment labels, velocity fields, and derived hemodynamic summaries) are available from the corresponding authors upon reasonable request and subject to a data-use agreement.

\bibliographystyle{elsarticle-harv}
\bibliography{bibliography}

\end{document}